\documentclass[aps,prb,twocolumn,superscriptaddress,longbibliography]{revtex4-2}
\usepackage{amsmath,amssymb,bm,mathtools}
\usepackage{graphicx}
\usepackage{booktabs}
\usepackage{float}
\usepackage{hyperref}
\hypersetup{colorlinks=true,linkcolor=blue,citecolor=blue,urlcolor=blue}
\graphicspath{{figures/}}
\newcommand{\Tr}{\operatorname{Tr}}
\newcommand{\LLL}{\mathrm{LLL}}
\newcommand{\ED}{\mathrm{ED}}

\begin{document}

\title{Spatial Correlations and Landau-Level Mixing of Bosons on the Haldane Sphere}

\author{Meng-Jie Wang}
\affiliation{Institute of Modern Physics, Northwest University, Xi'an 710127, China}
\author{Jun-Hui Zheng}
\email{junhui.zheng@nwu.edu.cn}
\affiliation{Institute of Modern Physics, Northwest University, Xi'an 710127, China}
\affiliation{Peng Huanwu Center for Fundamental Theory, Xi'an 710127, China}
\affiliation{Shaanxi Key Laboratory for Theoretical Physics Frontiers, Xi'an 710127, China}
\affiliation{Fundamental Discipline Research Center for Quantum Science and Technology of Shaanxi Province, Xi'an 710127, China}

\begin{abstract}
We investigate real-space two-body correlations and Landau-level mixing for repulsively interacting bosons on the Haldane sphere at monopole strength $q=1$. For the exact lowest-Landau-level (LLL) ground state, we derive the two-body correlation function for arbitrary even particle number, showing that scalar pairing is compatible with a coincidence correlation exceeding unity. The real-space bipartition yields an empirical scaling form for the entanglement entropy, combining logarithmic growth with particle number and a power-law dependence on the boundary length. The exact diagonalization (ED) beyond the LLL reveals an approximate fidelity scaling that suggests a ground-state validity criterion for the LLL approximation. The ED ground states remain singlets. Nevertheless, a small higher-Landau-level population can leave the fidelity close to unity while substantially reducing the coincidence correlation. These results demonstrate that fidelity alone is insufficient to capture the modification of local correlations, even when rotational symmetry and the singlet property are preserved.
\end{abstract}

\maketitle

\section{Introduction}\label{sec:intro}

Rotating gases provide a versatile platform for studying strongly correlated particles in the presence of uniform magnetic fields~\cite{Cooper2008,Viefers2008,CooperWilkinGunn2001}. Alternatively, the Haldane sphere with a monopole of magnetic charge $q$ at the spherical center offers a high-symmetry compact geometry without edges~\cite{Haldane1983,Dirac1931,WuYang1976,Greiter2011,Zhou2018}. For bosons, a small monopole charge yields a special setting distinct from quantum Hall systems in the thermodynamic limit, where the lowest Landau level (LLL) consists of only $2q+1$ orbitals yet the many-body Hilbert space remains rich enough to support nontrivial correlations. In our previous work~\cite{WangZhengCompanion}, the $q=1$ model was solved exactly in the LLL, revealing a rotationally invariant scalar-pair ground state with a Hafnian coordinate-space representation in the case of repulsive interactions. That work further examined symmetry-protected one-body correlations and their thermal rigidity in the LLL, and the transition between the rotationally symmetric states and the spontaneously symmetry-broken states obtained within the Gross--Pitaevskii mean-field theory.

\begin{figure}[t]
\includegraphics[width=0.7\columnwidth]{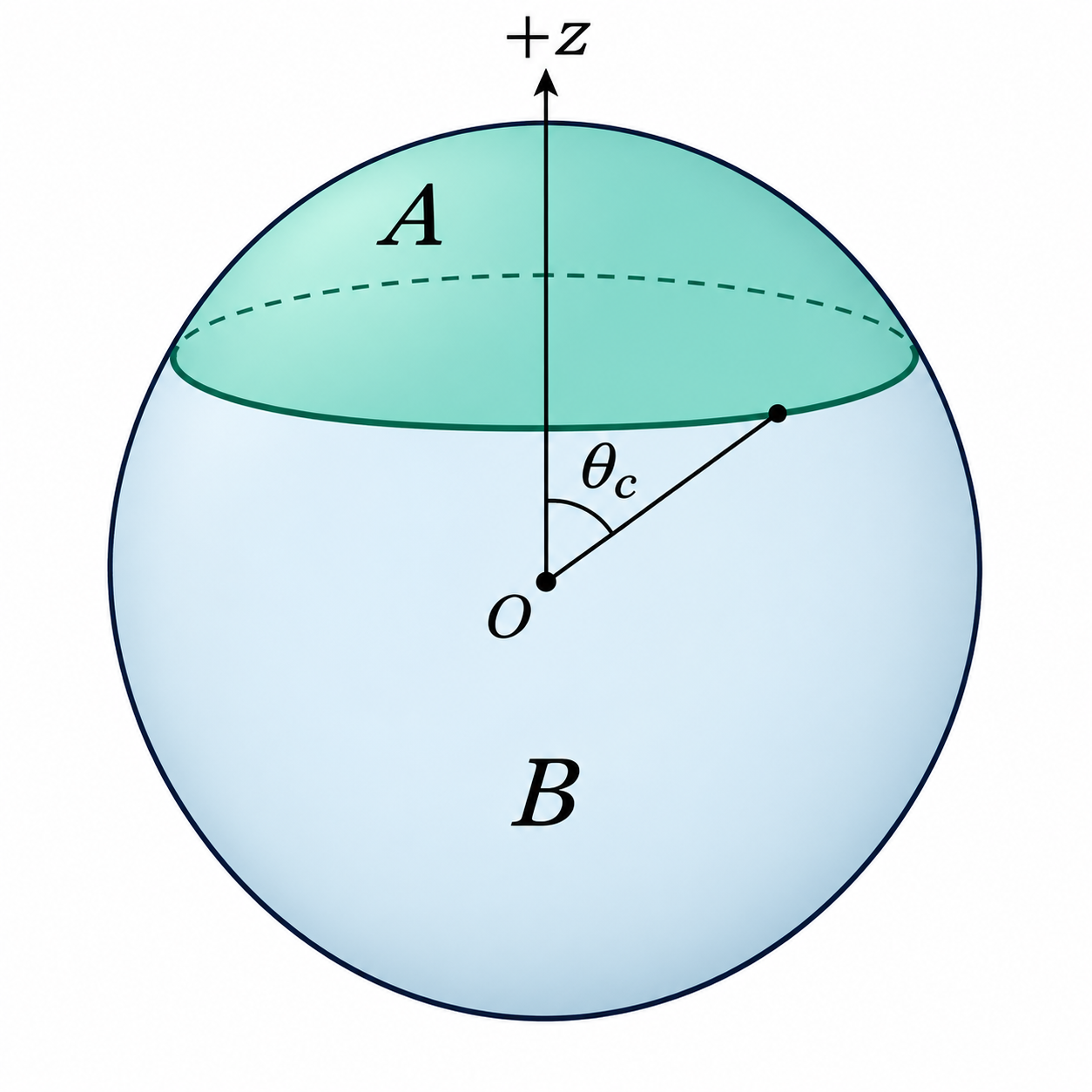}
\caption{\label{Haldane sphere} Real-space bipartition of the Haldane sphere by a latitude cut at polar angle $\theta_c$. The northern spherical cap $A$ (green), defined by $0\leq\theta\leq\theta_c$, and its complement $B$ (blue) partition the spherical surface. }
\end{figure}

The exact solution in the LLL makes it possible to study its pair structure appearing in real space, beyond the information contained in its energy and one-body observables.
Two complementary spatial diagnostics can address this question. The angular dependence of the two-body correlation function measures how pairs are distributed over the sphere, whereas the real-space entanglement spectrum describes the correlations in the bipartite system  formed by $A$ and $B$, separated by a latitude cut, as illustrated in Fig.~\ref{Haldane sphere}. Entanglement spectra are established probes of topological order in quantum Hall states~\cite{LiHaldane2008,Chandran2011,Thomale2010} and real-space partitions provide a spatially resolved framework~\cite{Zozulya2007,DubailReadRezayi2012,Sterdyniak2012,AnandSreejith2023}. For the known ground-state LLL singlet~\cite{WangZhengCompanion}, both can be constructed at finite particle number.

The LLL approximation has long been applied for rapidly rotating bosonic gases, but it breaks down with increasing particle number~\cite{MorrisFeder2006}. In electronic fractional quantum Hall systems, virtual transitions between Landau levels have been shown to modify effective interactions~\cite{BisharaNayak2009,SodemannMacDonald2013,SimonRezayi2013}. We therefore use exact diagonalization (ED) beyond the LLL approximation. When Landau levels are mixed, we examine the fidelity between the ED ground state and the LLL singlet, and the angular momentum and LLL occupations of the ground state. When interactions admix higher Landau levels, a loss of overlap with the LLL singlet need not imply a change in total angular momentum. Indeed, the ED ground state remains a rotational singlet even when acquiring higher Landau-level components.

The remainder of this paper is organized as follows. Section~\ref{sec:model} introduces the Hamiltonian, reviews the exact ground-state solution in the LLL approximation, and describes the multi-Landau-level ED method. In Sec.~\ref{sec:correlations}, we derive the two-particle reduced density matrix and the corresponding real-space correlation function, construct the reduced density matrix for latitude-defined bipartitions, and examine the particle-number and angular dependence of the entanglement entropy. Section~\ref{sec:mixing} investigates the scaling of the ground-state fidelity and its implications for the validity of the LLL approximation, relates the fidelity to the many-body LLL weight through rotational symmetry, and examines the higher-Landau-level occupations and the resulting changes in pair correlations. Finally, Sec.~\ref{sec:conclusion} discusses the physical implications of these results and summarizes our conclusions.


\section{Model and calculation method}\label{sec:model}

We consider $N$ identical spinless bosons of mass $M$ on the surface of the Haldane sphere of radius $R$ with magnetic charge $q=1$. The central magnetic monopole provides a vector potential that enters the covariant kinetic operator. The mechanical momentum is \(\boldsymbol{\Pi}=-i\hbar\boldsymbol{\nabla}'+ \mathbf A\), where \(\mathbf A = - \hat{\boldsymbol\phi} \,  (\hbar q/ R) \cot\theta \) is the gauge potential of the magnetic monopole  \cite{Jain2007} and \(\boldsymbol{\nabla}' =\hat{\boldsymbol{\theta}}\,R^{-1}\partial_\theta
+\hat{\boldsymbol{\phi}}\,(R\sin\theta)^{-1}\partial_\phi \) is the tangential gradient on the sphere. Here, \(\hat{\boldsymbol{\theta}}\) and \(\hat{\boldsymbol{\phi}}\) are the polar and azimuthal unit vectors. 
The total Hamiltonian with a repulsive contact interaction $(\lambda>0)$ reads~\cite{WangZhengCompanion}
\begin{equation}\label{eq:H}
\hat H=\sum_{i=1}^{N}\frac{\bm\Pi_i^2}{2M}
+\lambda\sum_{i<j}\delta^{(2)}(\bm r_i-\bm r_j),
\end{equation}
where $\delta^{(2)}(\bm r_i-\bm r_j) = \delta(\theta_i-\theta_j)\delta(\phi_i-\phi_j)/(R^2\sin\theta_i)$. The single-particle SU(2) rotation generator is
\(\hat{\boldsymbol l_i} = \mathbf r_i \times \boldsymbol{\Pi}_i + \hbar q\,{\mathbf r_i}/R \) and \(\boldsymbol{\Pi}_i^2=(\hat{\boldsymbol l}_i^2-\hbar^2q^2)/R^2\) \cite{WuYang1976}. In the absence of interaction, i.e., $\lambda=0$, the single-particle spectrum is 
\begin{equation}
\epsilon_{q,l}=\frac{\hbar^2}{2MR^2}\left[l(l+1)-q^2\right],
\end{equation}
and the corresponding eigenfunctions are 
the so-called monopole harmonics $Y_{q,l,m}(\Omega)$ with angular momentum quantum numbers $l=q,q+1,\ldots$ and $m=-l,\ldots,l$~\cite{WuYang1976,Greiter2011}. The first Landau-level gap is
\begin{equation}
\Delta_{q}=\epsilon_{q,q+1}-\epsilon_{q,q}=\frac{\hbar^2(q+1)}{MR^2}.
\end{equation}

\subsection{Exact solution in the LLL approximation}
In this subsection, for completeness, we summarize the exact solution in the LLL approximation based on our previous results \cite{WangZhengCompanion}. Within the LLL, all particles stay in the LLL with $l=q=1$. Therefore, the kinetic energy of each particle in any state of the LLL equals the constant $\epsilon_{1,1}$ and is thus physically irrelevant in determining the ground state. The residual Hamiltonian is captured entirely by the projected interaction in the LLL. The rotational invariance of the Hamiltonian permits its Haldane pseudopotential decomposition~\cite{Haldane1983,SimonRezayiCooper2007},
\begin{equation}
\hat H_{\rm int}^{\LLL}
=\sum_{i<j}\sum_{J=0,2}V_J\hat P_{J}(ij),
\end{equation}
where $\hat P_{ij}^{(J)}$ projects the two-particle states of particles $i$ and $j$ onto the channel with total pair angular momentum $\bm J = \bm l_i +\bm l_j$. For $q=1$, Bose exchange symmetry permits only $J=0,2$, and the projectors read \cite{WangZhengCompanion}
\begin{equation}
\hat P_{2}(ij)
=\frac{(\hat{\bm l}_i+\hat{\bm l}_j)^2}{6\hbar^2}, \qquad \hat P_{0}(ij)
= \hat{\mathbb{I}} - \hat P_{2}(ij).
\end{equation}
where $\hat{\bm l}_i^2=2\hbar^2$ in the LLL. The contact interaction acts only in the maximal-angular-momentum channel, giving $V_0=0$ and $V_2=9\lambda/(20\pi R^2)$ \cite{WangZhengCompanion}, since the two-body wavefunction with $J=0$ vanishes when the two particles coincide \cite{Haldane1983}. The resulting projected interaction is
\begin{equation}\label{eq:LLL_projected_H}
\hat H_{\rm int}^{\LLL}
=V_2\left[\frac{\hat{\bm L}^2}{6\hbar^2}
+\frac{N(N-2)}{3}\right],
\end{equation}
where $\hat{\bm L}=\sum_i\hat{\bm l}_i$ is the total angular momentum \cite{WangZhengCompanion}. The eigenstates of the Hamiltonian form representations of the total angular momentum. For the bosonic case, the representation under the identical-particle exchange symmetry decomposes as
\begin{equation}\label{eq:decomp}
\operatorname{Sym}^{N}(\mathcal H_{1})
=\mathcal H_N\oplus\mathcal H_{N-2}\oplus\cdots\oplus\mathcal H_{\text{min}},
\end{equation}
where $\mathcal H_{L}$ denotes the subspace with total angular momentum $L\hbar$. For even $N$, $\mathcal H_{\text{min}} = \mathcal H_{0}$. The $L=0$ LLL subspace is one-dimensional, and the highest total angular momentum is $ N \hbar$. For even $N$, the interaction splits the degenerate LLL many-body states. The split width is given by the energy difference between the $L=N$ and $L=0$ states: $E_s = V_2N(N+1)/6=3\lambda N(N+1)/(40\pi R^2)$.

The repulsive interaction with $V_2>0$ favors the smallest allowed total angular momentum, yielding the $L=0$ ground state for even $N$. The three LLL orbitals are labeled by $m=+1,0,-1$, with creation operators $a_1^\dagger$, $a_0^\dagger$, and $a_{-1}^\dagger$. Algebraically analogous scalar-pair constructions have developed in spin-1 Bose gases~\cite{LawPuBigelow1998,HoYip2000,KoashiUeda2000,StamperKurnUeda2013}, and the relation between symmetry and fragmented bosonic states with internal spin degrees of freedom has also been examined extensively~\cite{Mueller2006,DeSarlo2013}. Yet the three modes considered here are monopole orbitals rather than internal spin states. Following the convention in Ref.\,\cite{WangZhengCompanion}, we define the scalar-pair operator $\hat A^\dagger=a_1^\dagger a_{-1}^\dagger-\tfrac12(a_0^\dagger)^2$. For even $N$, the normalized singlet containing $N/2$ scalar pairs is
\begin{equation}\label{eq:pair}
|\Psi_{\rm pair}\rangle=
\frac{2^{N/2}}{\sqrt{(N+1)!}}
\bigl(\hat A^\dagger\bigr)^{N/2}|0\rangle.
\end{equation}
In the occupation number representation, the state is denoted as $|n_1,n_0,n_{-1}\rangle$, where $n_m$ is the number of particles in the $m$ state. With $2j$ denoting the occupation number of the $m=0$ orbital, the ground state can be written as (note that $L_z =0$ for the ground state for even $N$)
\begin{equation}\label{eq:coeffs}
|\Psi_{\rm pair}\rangle=\sum_{j=0}^{N/2}C_j|N/2-j,2j,N/2-j\rangle,
\end{equation}
where the coefficient can be calculated directly from \eqref{eq:pair}:
\begin{equation}
C_j=\frac{(-1)^j\,2^{N/2-j}(N/2)!\sqrt{(2j)!}}{j!\sqrt{(N+1)!}}.
\end{equation}


\subsection{Exact diagonalization beyond the LLL}\label{subsec:edmethod}

In the ED numerical calculations, we use the dimensionless interaction variable
\begin{equation}\label{eq:barlambda}
\bar\lambda=\frac{\lambda}{4\pi R^2\Delta_{q}},
\end{equation}
and quote energies in units of $\Delta_{q}$. The $q=1$ one-particle kinetic energy in these units is
\begin{equation}
\frac{\epsilon_{1,l}}{\Delta_{q}}=\frac{l(l+1)-1}{4},
\qquad l=1,2,\ldots.
\end{equation}
The contact-interaction matrix is evaluated in the monopole-harmonic basis using the occupation-number representation. Since $[\hat H,\hat{\bm L}^2]=[\hat H,\hat L_z]=0$, the Hamiltonian matrix admits an angular-momentum decomposition (i.e., block-matrix diagonalization). The ED basis consists of normalized bosonic occupation-number states $|\bm n\rangle = |\cdots,n_{lm}, \cdots \rangle$ over all included $(l,m)$ orbitals, subject to $\sum_{lm}n_{lm}=N$ and a fixed total $L_z/\hbar=\sum_{lm}n_{lm}m$. Similar methodological descriptions of ED studies for bosons with different flux and filling can be found in Refs.~\cite{RegnaultJolicoeur2003,RegnaultJolicoeur2004}. 

Numerically, we impose a cutoff on the noninteracting many-body energy:
\begin{equation}\label{eq:Ecut}
\sum_{lm}n_{lm}(\epsilon_{1,l}-\epsilon_{1,1})
\le E_{\rm cut}.
\end{equation}
The energy cutoff naturally imposes a constraint on the angular-momentum cutoff $l\leq l_{\max}$: the highest single-particle excitation (with the other particles staying in the LLL) has excitation energy $\epsilon_{1,l_\text{max}}-\epsilon_{1,1} < E_{\rm cut}$. Moreover, the next omitted single-particle level must lie above the many-body excitation-energy cutoff, i.e., $\epsilon_{1,l_{\max}+1}-\epsilon_{1,1}>E_{\rm cut}$. For example, we use $(l_{\max},E_{\rm cut}/\Delta_{q})=(7,17)$, where $\epsilon_{1,7}-\epsilon_{1,1} = 13.5\Delta_{q} < E_{\rm cut}$, while the $l=8$ excitation costs $17.5\Delta_{q}$ and therefore exceeds $E_{\rm cut}$.

In the ED calculation, we find the lowest eigenvector $|\Psi_{\ED}(\bar\lambda)\rangle$ and the corresponding energy $E_0$ in the $L_z=0$ sector. We further calculate the fidelity between the ED ground state and the analytical LLL scalar-pair state 
\begin{equation}
F_N=\bigl|\langle\Psi_{\rm pair}|\Psi_{\ED}\rangle\bigr|^2,\label{eq:Fdef}
\end{equation}
the probability that all \(N\) particles remain in the LLL,
\begin{equation}
W_{\LLL}=\langle\Psi_{\ED}|P_{\LLL}|\Psi_{\ED}\rangle,\label{eq:Wdef}
\end{equation}
where \(P_{\LLL}\) is the projection operator onto the many-body subspace in which all particles stay in the LLL, and the dimensionless expectation value of the squared total angular momentum, 
\begin{equation}
\langle\Psi_{\ED}|\hat{\bm L}^2|\Psi_{\ED}\rangle/\hbar^2,\label{eq:L2def}
\end{equation}
which equals \(L(L+1)\) for a state with definite total angular momentum quantum number \(L\). In the \(L_z=0\) sector, we have \(\langle \hat{\bm L}^2\rangle = \|\hat{L}_+|\Psi_{\ED}\rangle\|^2\).

\section{Spatial correlations in the LLL approximation}\label{sec:correlations}

\subsection{Two-particle reduced density matrix}

As mentioned above, Bose symmetry restricts two particles in the \(q=1\) LLL to the exchange-symmetric channels with total pair angular momentum \(J=0\) and \(J=2\) \cite{Haldane1983}. Therefore, for the normalized two-particle reduced density operator $\varrho_2$ with $\Tr\varrho_2=1$, SU(2) invariance gives~\cite{Schliemann2003}
\begin{equation}\label{eq:rho2}
\varrho_2=w_0 \hat P_0+\frac{w_2}{5}\hat P_2,
\end{equation}
where $\hat P_J=\sum_{M=-J}^{J}|J,M\rangle\langle J,M|$ projects onto the two-particle subspace of total angular momentum $J$. The coefficient $w_J=\Tr(\varrho_2 \hat P_J)$ is the probability that a selected pair occupies this channel. Rotational invariance assigns equal weights to the $2J+1$ magnetic substates within each channel, accounting for the factor $1/5$ in the $J=2$ term. Using $\Tr \hat P_J=2J+1$ and the normalization $\Tr\varrho_2=1$, we obtain $w_0+w_2=1$.

The channel weights can be evaluated for the many-body ground state. Using $\hat{\bm L}=\sum_i\hat{\bm l}_i$, $\hat{\bm l}_i^2=2\hbar^2$, and the fact that $\langle\hat{\bm L}^2\rangle= \sum_i \hat{\bm l}_i^2 + \sum_{i\neq j} \langle\hat{\bm l}_i\cdot\hat{\bm l}_j\rangle = 0$ for the singlet ground state in the case of even $N$, we find from permutation symmetry that, for any $i\ne j$,
\begin{equation}
\frac{\langle\hat{\bm l}_i\cdot\hat{\bm l}_j\rangle}{\hbar^2}
=-\frac{2}{N-1}.
\end{equation}
Moreover, $\hat P_2(ij)=(\hat{\bm l}_i + \hat{\bm l}_j)^2/ (6\hbar^2) = [\hat{\bm l}_i\cdot\hat{\bm l}_j/\hbar^2+2]/3$ \cite{WangZhengCompanion}. Taking its expectation value therefore yields
\begin{equation}\label{eq:w}
w_2=\frac{2(N-2)}{3(N-1)},\qquad
w_0=\frac{N+1}{3(N-1)}.
\end{equation}
A similar analysis can be generalized to the case of odd $N$.
Note that even though the many-body singlet is fully determined by the scalar-pair operators \eqref{eq:pair}, this does not imply that an arbitrary pair of particles is in the $J=0$ channel. The coherent sum over pair coverings (Hafnian form) leaves a finite $J=2$ probability for all $N>2$ (for the real-space representation of the ground state, see Ref.~\cite{WangZhengCompanion}) .

\subsection{Two-particle distribution}

The monopole harmonics $Y_{1,1,m}(\Omega)$ are normalized with respect to $d\Omega=\sin\theta d\theta d\phi$ and $\Omega=(\theta, \phi)$ is the angular coordinate on the sphere. The corresponding area-normalized orbitals are $Y_{1,1,m}(\Omega)/R$. The two-particle wavefunctions with total angular momentum $|J,M\rangle$ are
\begin{equation}
\Phi_{JM}(\Omega,\Omega')
=\sum_{m,m'}
\langle1m;1m'|JM\rangle
\frac{Y_{1,1,m}(\Omega)Y_{1,1,m'}(\Omega')}{R^2},
\end{equation}
with Clebsch--Gordan coefficients  $\langle1m;1m'|JM\rangle$ \cite{WuYang1976}. 
The wavefunction is normalized, $\int dA\,dA'\, |\Phi_{JM}(\Omega,\Omega')|^2=1$, where $dA=R^2d\Omega$.
Equation~\eqref{eq:rho2} gives the two-particle position probability density
\begin{equation}
p_2(\Omega,\Omega')=\langle \Omega,\Omega'| \varrho_2  | \Omega,\Omega'\rangle, 
\end{equation}
which depends only on the separation $\gamma$ between $\Omega$ and $\Omega'$. Therefore,
\begin{equation}
p_2(\gamma) \equiv p_2(\Omega,\Omega') =w_0K_0(\gamma)+\frac{w_2}{5}K_2(\gamma),
\end{equation}
where 
\begin{equation}
K_J(\gamma)=\sum_{M=-J}^{J}
|\Phi_{JM}(\Omega,\Omega')|^2.
\end{equation}
$p_2$ is normalized by $\int dA\,dA'\,p_2(\gamma)=1$.

By rotational symmetry, we may place one particle at the north pole, so that the polar angle of the other equals $\gamma$. With $x=\sin^2(\gamma/2)$, the squared amplitudes are \cite{WuYang1976}
\begin{equation}
\frac{|Y_{1,1,m}(\gamma)|^2}{R^2}
=\frac{3}{4\pi R^2}
\begin{cases}
(1-x)^2, & m=+1,\\
2x(1-x), & m=0,\\
x^2, & m=-1.
\end{cases}
\end{equation}
Combining these amplitudes with the Clebsch--Gordan coefficients yields
\begin{equation}
K_0(\gamma)=\frac{3 x^2}{(4\pi R^2)^2}, \qquad
K_2(\gamma)=\frac{9\left(1-x+{x^2}/{6}\right)}{(4\pi R^2)^2}
.
\end{equation}
Together with the coefficients \eqref{eq:w}, this gives the two-particle
position probability density $p_2(\gamma)$. Note that $K_0(\gamma)$  increases monotonically with $\gamma$ while  $K_2(\gamma)$ decreases monotonically, indicating that the  $J=0$ pair prefers to stay apart whereas the $J=2$ pair prefers to stay close.

\subsection{Two-particle correlations in the LLL}

The normalized normally ordered pair correlation is
\begin{equation}\label{eq:g2def}
g_N^{(2)}(\Omega,\Omega')
=\frac{\langle\hat\Psi^\dagger(\Omega)\hat\Psi^\dagger(\Omega')
\hat\Psi(\Omega')\hat\Psi(\Omega)\rangle}
{n(\Omega)n(\Omega')},
\end{equation}
where $n(\Omega)=\langle\hat\Psi^\dagger(\Omega)\hat\Psi(\Omega)\rangle$ is the particle density on the sphere \cite{NaraschewskiGlauber1999}. For the rotationally symmetric singlet, $n(\Omega)=N/(4\pi R^2)$ is uniform \cite{WangZhengCompanion}, and $g^{(2)}$ depends only on the angular separation $\gamma$. The normally ordered two-body density is 
\begin{equation}
\langle\hat\Psi^\dagger(\Omega)\hat\Psi^\dagger(\Omega')
\hat\Psi(\Omega')\hat\Psi(\Omega)\rangle =  N(N-1)p_2(\gamma).
\end{equation}
Dividing by the squared uniform density therefore gives
\begin{equation}\label{eq:g2exact}
g_N^{(2)}(\gamma)
=\frac{3(2N+1)x^2-6(N-2)x+6(N-2)}{5N},
\end{equation}
for even $N$. In particular, we have
\begin{equation}\label{eq:g2limit}
g_N^{(2)}(0)=\frac{6(N-2)}{5N},\qquad
g_N^{(2)}(\pi)=\frac{3(2N+1)}{5N}.
\end{equation}

\begin{figure}[t]
\includegraphics[width=\columnwidth]{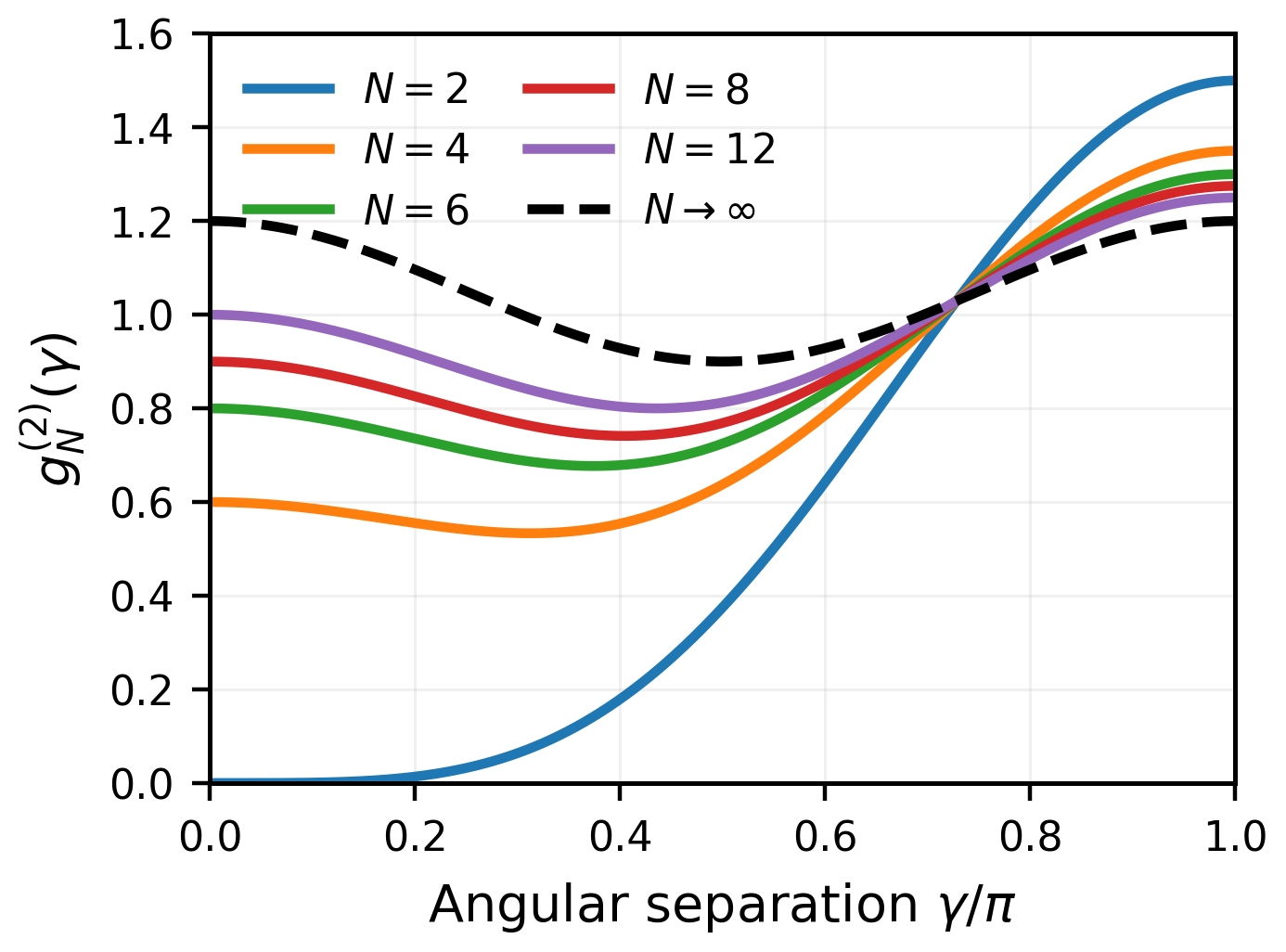}
\caption{\label{fig:g2} Exact normalized two-body correlation $g_N^{(2)}(\gamma)$ of the $q=1$ LLL scalar-pair singlet for $N=2,4,6,8,12$. The dashed curve shows the $N\to\infty$ limit, $g_\infty^{(2)}(\gamma)=\frac{6}{5}(1-x+x^2)$, where $x=\sin^2(\gamma/2)$ and $\gamma$ is the angular separation between two particles. }
\end{figure}

Figure~\ref{fig:g2} shows the $N$ dependence of the resulting spatial correlations, which resolve the microscopic redistribution among relative-angular-momentum channels.
Only the $J=2$ channel contributes at coincidence point ($\gamma = 0$), giving $g_N^{(2)}(0)=9(N-1)w_2/(5N)$. For $N=2$, the pair occupies only the $J=0$ channel and its wave function, proportional to $(u_1v_2-v_1u_2)^2$ \cite{WuYang1976}, vanishes at coincidence. Here $u_j = \cos({\theta_j}/{2}) e^{i\phi_j/2}$ and $v_j = \sin({\theta_j}/{2}) e^{-i\phi_j/2}$. 
For larger even $N$, the coherent superposition of pair coverings leaves a nonzero $J=2$ weight \cite{WangZhengCompanion}. 
$g_N^{(2)}(0)$ reaches $1$ at $N=12$ and approaches $6/5$ in the large-$N$ limit, while $g_N^{(2)}(\pi)$ approaches the same limit from above. 
The persistence of scalar pairing is thus compatible with $g_N^{(2)}(0)\geq1$. Moreover, $w_2$ directly measures the interaction-penalized component of a selected pair and determines the LLL interaction energy through $\langle\hat H_{\rm int}^{\LLL}\rangle= \frac{N(N-1)}{2}V_2 w_2$. For large $N$, $w_2\rightarrow 2/3$ and $w_0 \rightarrow 1/3$, and the non-monotonic angular dependence of $g_N^{(2)}(\gamma)$ reflects the competition between the two channels.


\subsection{Bipartite structure}\label{sec:entanglement}

We partition the sphere into a northern cap $A(\theta_c)$ with $0\le\theta\le\theta_c$ and its complement $B(\theta_c)$, as shown in Fig.\ref{Haldane sphere}. The reduced density matrix 
\begin{equation}
\rho_A(\theta_c)=\Tr_B[|\Psi_{\rm pair}\rangle
\langle\Psi_{\rm pair}|]
\end{equation}
acts on the Fock space of particles localized within $A$. Since each LLL orbital has support on both sides of the latitude cut, a spatial bipartition requires splitting each wave function into local pieces~\cite{DubailReadRezayi2012,Sterdyniak2012}.

Let $z=\cos\theta_c$. The probabilities that orbital $m$ lies in the northern cap is $p_m(\theta_c) = \int_0^{\theta_c} \int_0^{2\pi}d\Omega |Y_{1,1,m}(\Omega)|^2$. Explicitly,
\begin{align}\label{eq:ps}
p_{1}(\theta_c)&= 1- \frac{(1+z)^3}{8},\\
p_0(\theta_c)&=\frac{2-3z+z^3}{4},\\
p_{-1}(\theta_c)&=\frac{(1-z)^3}{8}.
\end{align}
For $\theta_c=\pi/2$, $(p_1,p_0,p_{-1})=(7/8,1/2,1/8)$. 

Let $\phi_m(\Omega)=Y_{1,1,m}(\Omega)/R$. The normalized regional wavefunctions are defined as 
\begin{equation}
\phi_{A,m}=\frac{\chi_A\phi_m}{\sqrt{p_m}},
\qquad
\phi_{B,m}=\frac{\chi_B\phi_m}{\sqrt{1-p_m}},
\end{equation}
where $\chi_A(\Omega) =1$ for $\Omega \in A$ and vanishes on $B$, and $\chi_B(\Omega) =1$ for $\Omega \in B$ and vanishes on $A$. For a latitude cut, azimuthal symmetry preserves orthogonality between distinct $m$ values within each region, while the disjoint supports ensure orthogonality between the $A$ and $B$ modes. Define the annihilation and creation operators $a_{\chi,m} ,a_{\chi,m}^\dagger$ associated with $\phi_{\chi,m}$ for $\chi =A,B$.
They obey
\begin{equation}
[a_{\chi,m},a_{\chi',m'}^\dagger]
=\delta_{\chi,\chi'}\delta_{mm'}.
\end{equation}
The global creation operators consequently satisfy 
\begin{equation}\label{eq:split}
a_m^\dagger=\sqrt{p_m}\,a_{A,m}^\dagger
+\sqrt{1-p_m}\,a_{B,m}^\dagger.
\end{equation}
Equation~\eqref{eq:split} implements a real-space bipartition.

\subsection{von Neumann
entropy}
From Eq.~\eqref{eq:coeffs}, we have
\begin{equation}
|\Psi_{\rm pair}\rangle=\sum_{j=0}^{N/2}C_j  \frac{(a^\dagger_1)^{N/2-j} (a^\dagger_0)^{2j} (a^\dagger_{-1})^{N/2-j}}{(N/2-j)!\sqrt{(2j)!}}|0\rangle.
\end{equation}
Using the decomposition \eqref{eq:split}, we can write the wavefunction in the occupation-number representation with orthogonal basis $\phi_{\chi,m}$.  Tracing out the $B$ part, we can obtain the reduced density matrix $\rho_A(\theta_c)$ in the occupation-number representation of $\phi_{A,m}$. Define the coefficient matrix 
\begin{equation}\label{eq:A}
\begin{split}
&\mathcal A_{\bm r,\bm s}(\theta_c)
=\sum_{j=0}^{N/2}C_j\,
\delta_{r_1+s_1,\,\frac{N}{2}-j} \delta_{r_0+s_0,\,2j} \delta_{r_{-1}+s_{-1},\,\frac{N}{2}-j} \times \\
&~~~\prod_{m}
\left\{\binom{r_m+s_m}{r_m}^{1/2}
 [p_m(\theta_c)]^{r_m/2}\bigl[1-p_m(\theta_c)\bigr]^{s_m/2}\right\},
 \end{split}
\end{equation}
where $\bm r =(r_1,r_0,r_{-1})$ and $\bm s =(s_1,s_0,s_{-1})$. The reduced density matrix becomes $\rho_A=\mathcal A\mathcal A^\dagger$. Its nonzero eigenvalues $\{\lambda_\alpha\}$ are the squared singular values of $\mathcal A$. The von Neumann entropy is
\begin{equation}\label{eq:S}
S_A=-\sum_\alpha\lambda_\alpha\ln\lambda_\alpha.
\end{equation}
Thus the spatial partial trace is reduced to a finite matrix problem.

\begin{figure}[t]
\includegraphics[width=\columnwidth]{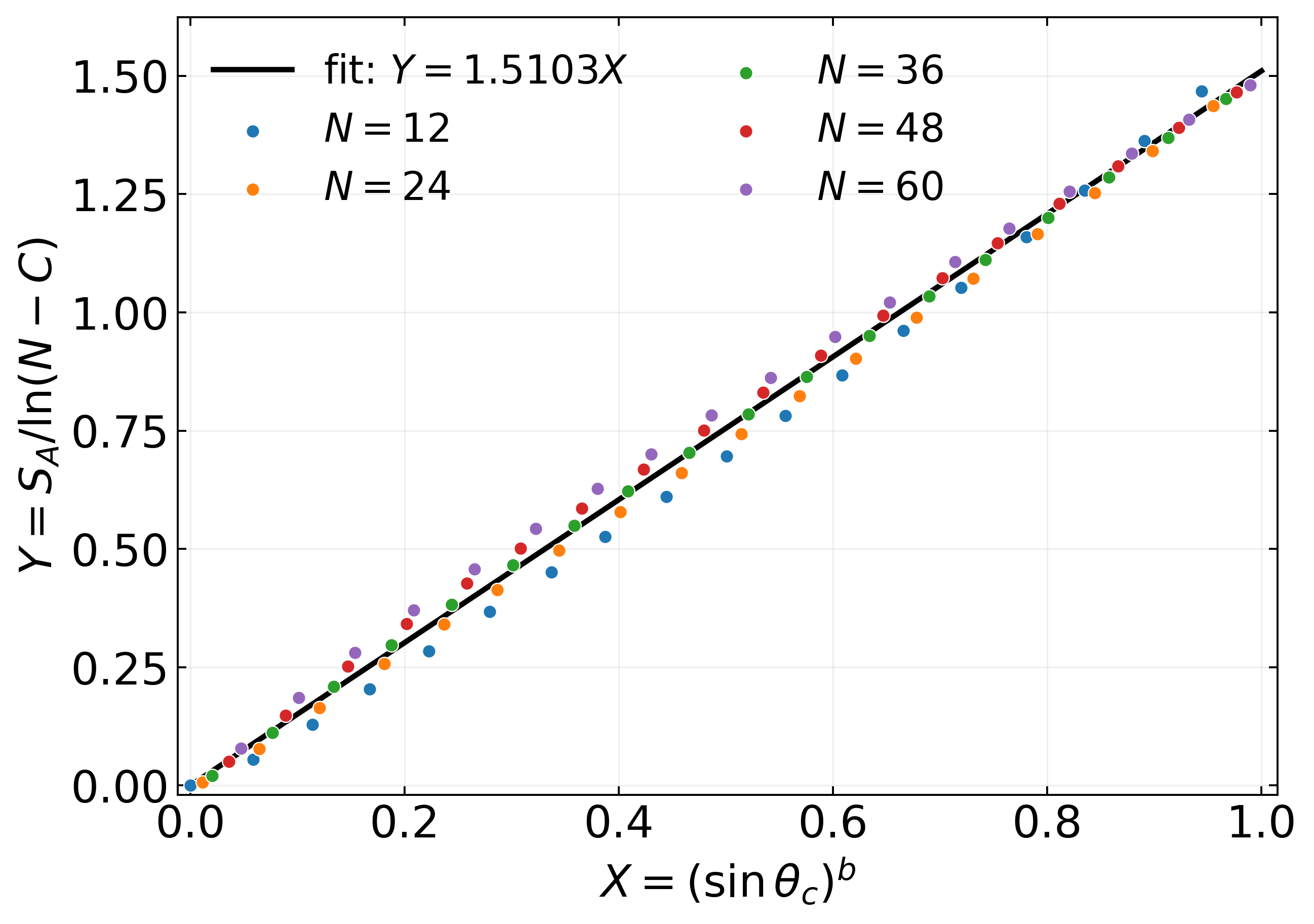}
\caption{\label{fig:entropy_scaling_collapse} Approximate finite-$N$ collapse of the real-space entanglement entropy of the $q=1$ LLL scalar-pair state. The rescaled entropy $S_A/\ln(N-C)$ is plotted against $(\sin\theta_c)^b$ for $N=12,24,36,48,60$. The common parameters $b=1.2019$, $C=2.3385$, and $\alpha=1.5103$ are obtained by a joint least-squares fit to $S_A=\alpha\ln(N-C)(\sin\theta_c)^b$. Colored markers represent entropy data points for different particle numbers. The solid black line shows $Y=\alpha X$.}
\end{figure}

Figure~\ref{fig:entropy_scaling_collapse} plots the entropy as a function of $\sin\theta_c$ for $N=12,24,36,48$ and $60$. Note that $\sin\theta_c$ is proportional to the perimeter of the $A$-$B$ boundary. We fit the data with the function
\begin{equation}
S_A(N,\theta_c)\simeq
\alpha \,\ln (N - C)\,(\sin\theta_c)^{b},
\end{equation}
where  $\alpha$, $C$, and $b$ are fitting parameters. For a gapped system, the entanglement entropy is usually expected to linearly depend on $\sin\theta_c$~\cite{KitaevPreskill2006,RodriguezSierra2009}; here, however, the spherical geometry and finite size modify this picture, and the fit gives $b= 1.2019$. The logarithmic growth with 
$N$ is empirical \cite{DingYang2009,DellAnna2022,WisemanVaccaro2003,GoldsteinSela2018,Song2012,Oblak2022}, with 
$C$ as a finite particle number correction.

\section{Landau-level mixing effects}\label{sec:mixing}

In this section, we consider Landau-level mixing effects beyond the LLL. We perform ED calculations to obtain the fidelity between the ED ground state and the analytical LLL ground state, the weight of the LLL component, and the total angular momentum of the ED ground state.

\begin{figure}[t]
\centering
\includegraphics[width=\columnwidth]{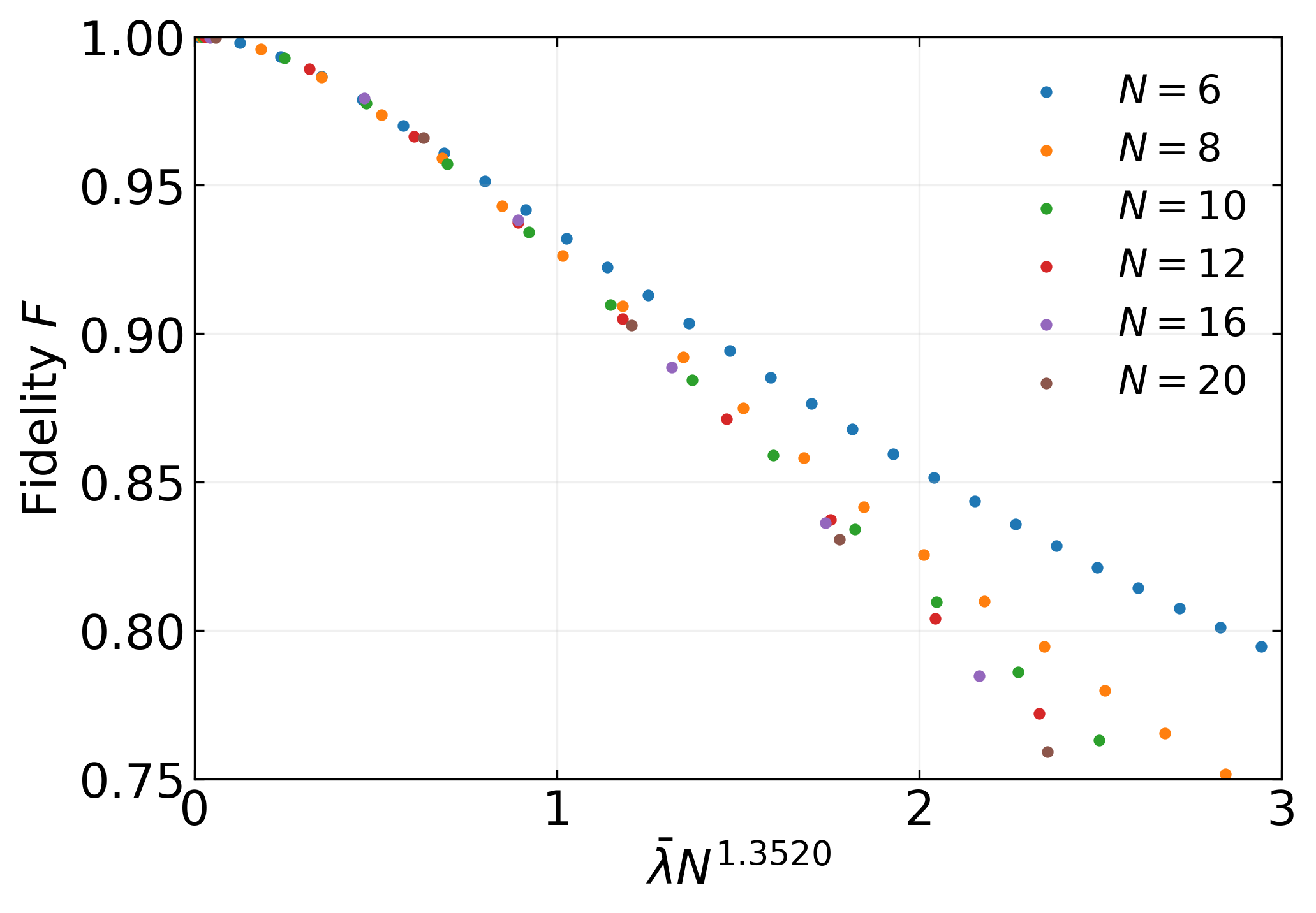}
\caption{Fidelity $F_N$ between the multi-Landau-level ED ground state and the analytical LLL singlet as a function of the rescaled interaction strength $\bar\lambda N^{1.352}$ for $N=6,8,10,12,16,$ and $20$ at $q=1$. The fitting exponent $1.352$ yields an approximate data collapse in the high-fidelity regime ($0.9\leq F_N\leq1$), while deviations emerge as Landau level mixing becomes stronger.}
\label{fig:F}
\end{figure}

\subsection{Fidelity loss under Landau-level mixing}

We perform multi-Landau-level ED at $q=1$ for $N=6,8,10,12,16,$ and $20$ with $(l_{\max},E_{\rm cut}/\Delta_q)=(7,17)$. For each $N$, the ground-state fidelity $F_N$ defined in Eq.~\eqref{eq:Fdef} decreases monotonically with increasing interaction strength $\bar\lambda$. At fixed $\bar\lambda$, larger $N$ have lower fidelities. As shown in Fig.~\ref{fig:F}, we plot $F_N$ against $x=\bar\lambda N^\alpha$ with the fitting exponent $\alpha=1.352$, so that the six curves collapse into approximate agreement for $0.9\leq F_N\leq1$.

The fidelity in turn gives the range of validity of the LLL approximation. The strongest condition for the LLL approximation to be valid comes from the split width of the LLL interaction \eqref{eq:LLL_projected_H}, $E_s \ll \Delta_q$ \cite{WangZhengCompanion}, which gives $\lambda n N \ll  \Delta_q $, where $n=N/(4\pi R^2)$.
A weaker estimate of the validity of the LLL approximation for the ground state is the mean-field condition $\lambda n \ll \Delta_q$ \cite{MorrisFeder2006}.  Note that in the ED result $\bar\lambda N^{1.352}=(\lambda n/\Delta_q)N^{0.352}$, which indicates that the validity condition of the LLL ground state is $\lambda n N^{0.352} \ll \Delta_q$. This
lies between two estimates. Note that the scaling inferred from Fig.~\ref{fig:F} concerns the global overlap of the ground state, not the entire LLL spectrum.

\subsection{LLL occupation and angular momentum}

To interpret the fidelity loss and to understand the distribution of the ED ground state, we calculate the probability that all \(N\) particles remain in the LLL,
$W_{\LLL}=\langle\Psi_{\ED}|P_{\LLL}|\Psi_{\ED}\rangle
$. Note that due to the $SU(2)$ symmetry, the many-body projector $P_{\LLL}$ commutes with $\hat{\bm L}$, and the ED ground states still form a representation of the total angular momentum $\hat{\bm L}$. For even $N$ at $q=1$, the LLL contains a unique rotational singlet [Eq.~\eqref{eq:decomp}]. If $|\Psi_{\ED}\rangle$ still has $L=0$, its LLL projection must satisfy
\begin{equation}\label{eq:projection_identity}
P_{\LLL}|\Psi_{\ED}\rangle
=c(\bar\lambda)|\Psi_{\rm pair}\rangle,
\end{equation}
where $c(\bar\lambda)=\langle\Psi_{\rm pair}|\Psi_{\ED}\rangle$. Since $P_{\LLL}$ is an orthogonal projector, Eqs.~\eqref{eq:Fdef} and~\eqref{eq:Wdef} give
\begin{equation}\label{eq:F=W}
F_N(\bar\lambda)=W_{\LLL}(\bar\lambda)=|c(\bar\lambda)|^2.
\end{equation}

\begin{figure*}[t]
\includegraphics[width=.92\textwidth]{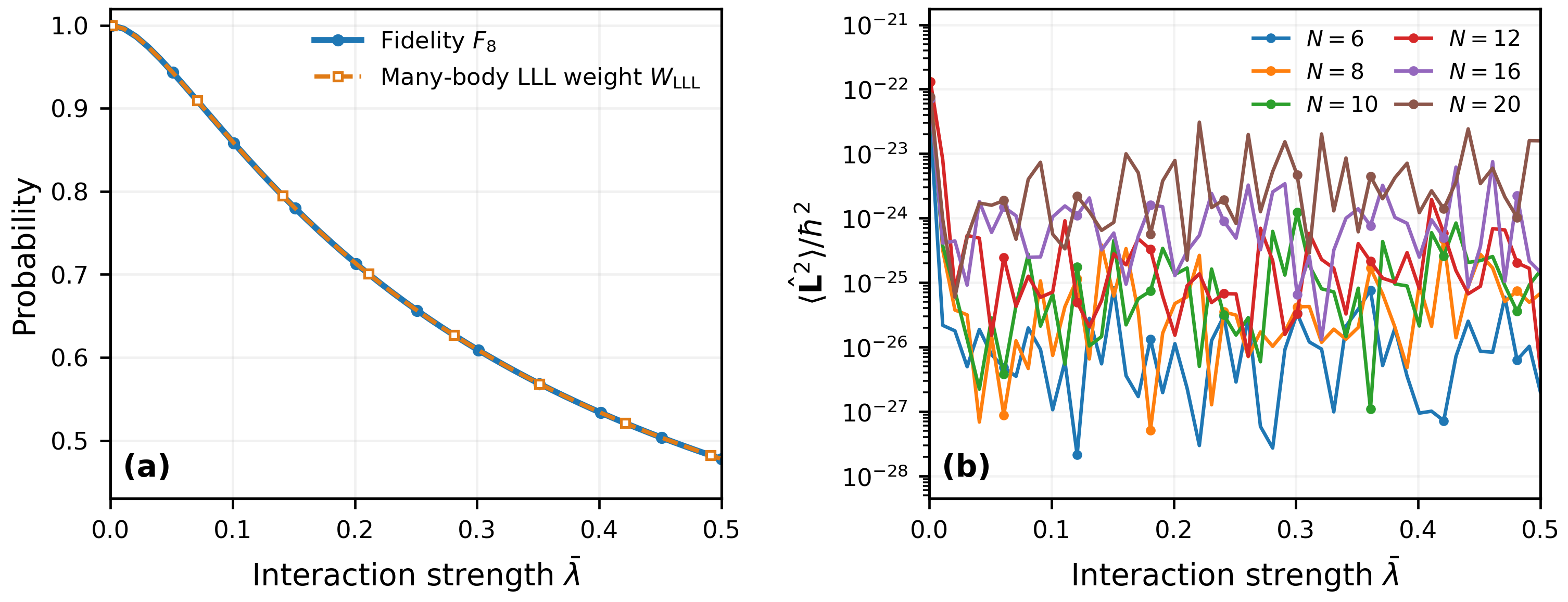}
\caption{\label{fig:L2} (a) Fidelity and the LLL projection weight for $N=8$; they are equal by Eq.~\eqref{eq:F=W} for a singlet ground state. (b) $\langle\hat{\bm L}^2\rangle/\hbar^2$ computed independently, indicating $L=0$.}
\end{figure*}

Figure~\ref{fig:L2}(a) illustrates this agreement for $N=8$. The independently calculated fidelity and many-body LLL weight satisfy $|F_N-W_{\LLL}|\leq4.5\times10^{-16}$ throughout the parameter range. Thus, $1-F_N$ is the probability that at least one particle occupies a higher Landau level. 
In Fig.~\ref{fig:L2}(b), we present the independently evaluated $\langle\hat{\bm L}^2\rangle/\hbar^2$ for different particle numbers and different interaction strengths, which remains below $1.4\times10^{-22}$. We confirm that even through the higher Landau levels are involved at stronger interaction, the ground state retains a rotational singlet.

\begin{figure*}[t]
\centering
\includegraphics[width=0.95\textwidth]{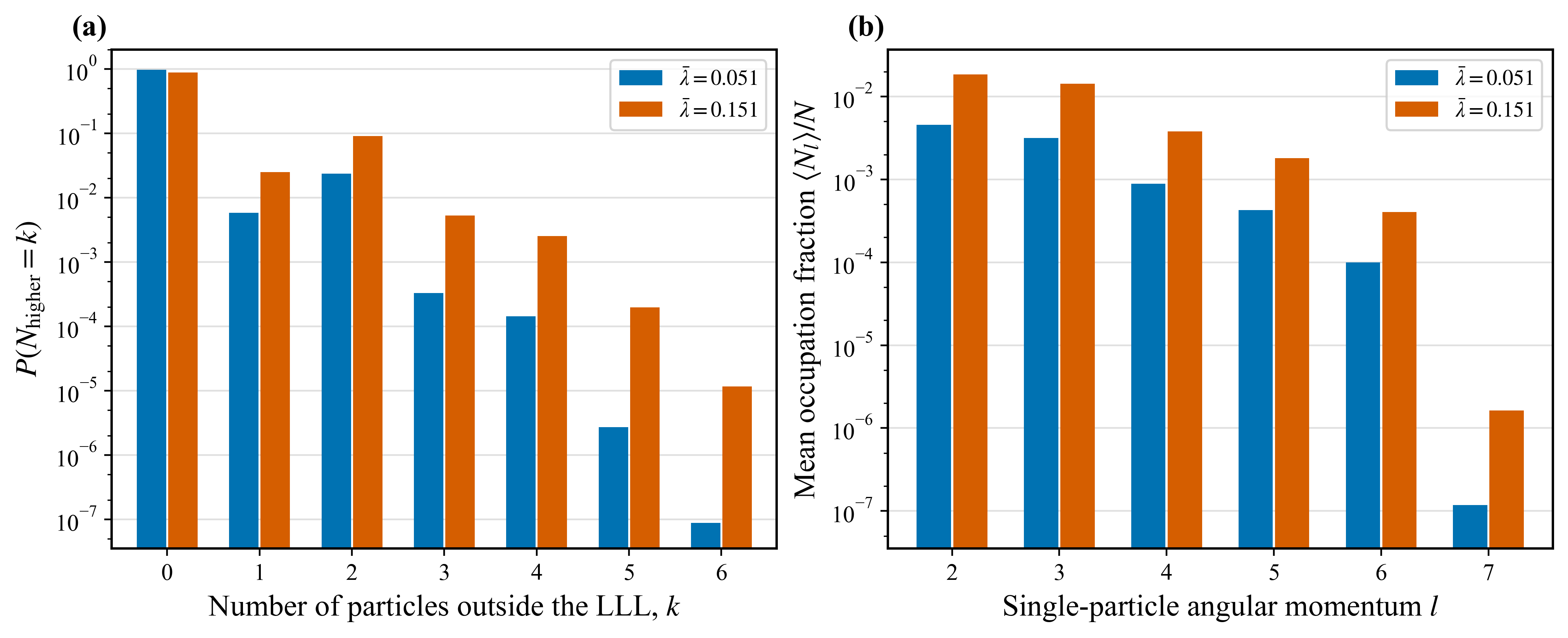}
\caption{\label{fig:high_LL_components}Higher-Landau-level components of the ED ground state for $q=1$, $N=6$, and $(l_{\max},E_{\rm cut}/\Delta_q)=(7,17)$. (a) Probability $P(N_{\rm higher}=k)$ that exactly $k$ particles lie outside the LLL. (b) Mean occupation fraction $\langle N_l\rangle/N$ in each higher Landau level. Blue and orange bars correspond to $\bar\lambda=0.051$ and $0.151$, respectively. Both vertical axes are logarithmic.}
\end{figure*}

\subsection{Occupations of higher Landau levels}\label{sec:pair_mixing}

To see how many particles occupy higher Landau levels, we present in Fig.~\ref{fig:high_LL_components}(a) the distribution of $N_{\rm higher}$ for $N=6$ at $(l_{\max},E_{\rm cut}/\Delta_q)=(7,17)$. As $\bar\lambda$ increases from $0.051$ to $0.151$, the probability $P(N_{\rm higher}=0)=W_{\LLL}$ decreases from $0.97009$ to $0.87642$. At both interaction strengthes, the $N_{\rm higher}=2$ sector accounts for most of the remaining probability. Figure~\ref{fig:high_LL_components}(b) resolves the mean occupation number at different Landau levels. The $l=2$ and $l=3$ Landau levels carry most of non-LLL population. The mean fraction of particles outside the LLL, $\langle N_{\rm higher}\rangle/N = \sum_k k P(k) /N$, increases from $0.00911$ to $0.03885$. At $\bar\lambda=0.151$, only $3.89\%$ of the particles are outside the LLL on average, yet the probability that at least one particle occupies a higher Landau level is about $12.4\%$.

\begin{figure*}[t]
\centering
\includegraphics[width=0.95\textwidth]{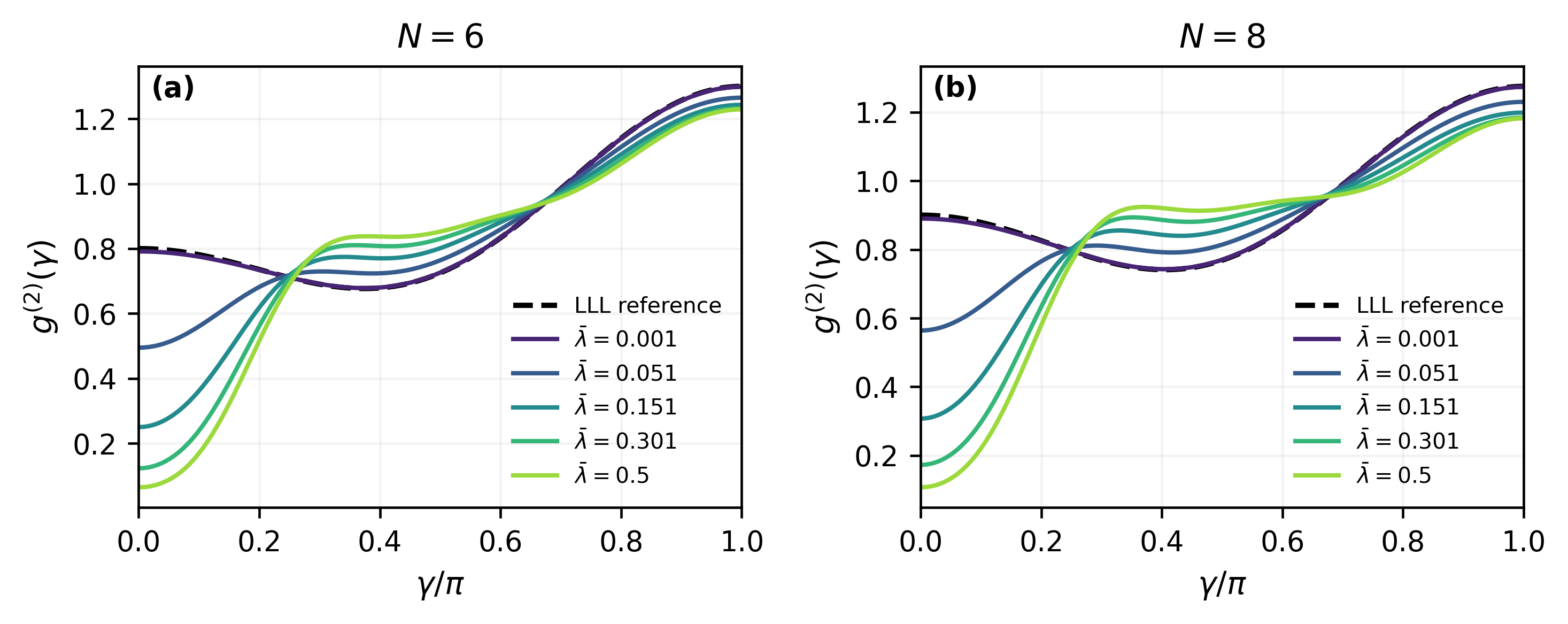}
\caption{\label{fig:ED_g2_pair_mixing}Two-body correlations with Landau-level mixing at monopole strength $q=1$ for (a) $N=6$ and (b) $N=8$. The solid curves show the ED results at the indicated interaction strengths $\bar\lambda$, while the black dashed curves show the analytical LLL reference. Here $\gamma$ is the angular separation between two particles.}
\end{figure*}

\subsection{Two-body correlations of the full ED state}
Although the ED ground state retains a singlet, the full two-body density receives contributions from higher Landau levels. Figure~\ref{fig:ED_g2_pair_mixing} compares the full ED correlation \eqref{eq:g2def} with the analytical LLL result \eqref{eq:g2exact} for $N=6$ and $8$, using the cutoff $(l_{\max},E_{\rm cut}/\Delta_q)=(7,17)$. In the weak-interaction limit, for example at $\bar\lambda=0.001$, the curves nearly coincide with their respective LLL references. As $\bar\lambda$ increases, $g_{\ED}^{(2)}(0)$ decreases sharply, whereas $g_{\ED}^{(2)}(\pi)$ decreases more modestly. The loss of pair probability at small and large $\gamma$ is compensated by an enhancement at intermediate angles.

To quantify this redistribution, we set $u=\cos\gamma$. We define the relative distance between the ED and LLL pair correlations, 
\begin{equation}\label{eq:pair_mixing_Dg}
D_g(\bar\lambda) = \frac{ \int_0^\pi \sin\gamma ~d\gamma 
 ~\bigl|g_{\ED}^{(2)}(\gamma)-g_{\LLL}^{(2)}(\gamma)\bigr|}{
 \int_0^\pi \sin\gamma ~d\gamma~ g_{\LLL}^{(2)}(\gamma) }.
\end{equation}

Table~\ref{tab:cutoff_g2} reports $g_{\ED}^{(2)}(0)$, $g_{\ED}^{(2)}(\pi)$, and $D_g(\bar\lambda) $ for $N=6$ at the interaction strengths $\bar\lambda=0.051$ and $0.151$, using different cutoffs $(l_{\max},E_{\rm cut}/\Delta_q)=(7,17)$, $(8,19)$, $(8,21)$, and $(9,26)$.  In particular, for $(l_{\max},E_{\rm cut}/\Delta_q)=(7,17)$, the fidelity at $\bar\lambda=0.051$ is still $0.97009$ (see \ref{sec:pair_mixing}), yet the contact value falls from $0.8$ in the LLL to $0.49469$ in the full ED state, a reduction of about $38\%$. In contrast, $D_g=0.05137$ indicates that the change in the pair correlation is less than $5.2\%$.
A high global fidelity can thus coexist with a sizable change in a local correlation. Larger cutoffs extend the energy window and, for $(9,26)$, add one more Landau level. Across all cutoffs and both interaction strengths, the contact value stays below the LLL value $0.8$, and $D_g$ remains nonzero and increases with $\bar \lambda$.

The contact interaction gives the relation
\begin{equation}\label{eq:pair_mixing_contact}
\frac{\langle\hat H_{\rm int}\rangle}{\Delta_{q}}=\frac{N^2\bar\lambda}{2}\,g_{\ED}^{(2)}(0).
\end{equation}
At fixed $\bar\lambda$, the suppression of $g_{\ED}^{(2)}(0)$ relative to the LLL reference corresponds to a lower contact-interaction energy. Thus, Landau-level mixing can suppress short-range correlations in the full singlet. The cutoff comparison in Table \ref{tab:cutoff_g2} also supports this trend.

\begin{table}[t]
\caption{\label{tab:cutoff_g2} The results of $g_{\ED}^{(2)}(0)$, $g_{\ED}^{(2)}(\pi)$, and the 
relative difference $D_g(\bar\lambda)$ for $N=6$ at the interaction strengths $\bar\lambda=0.051$ and $0.151$, using different cutoffs.  Here, $e_{\rm cut}=E_{\rm cut}/\Delta_q$. }
\setlength{\tabcolsep}{3pt}
\begin{ruledtabular}
\begin{tabular}{ccccc}
$(l_{\max},e_{\rm cut})$ & $\bar\lambda$ & $g_{\ED}^{(2)}(0)$ & $g_{\ED}^{(2)}(\pi)$ & $D_g$\\
$(7,17)$ & $0.051$ & $0.49469$ & $1.26510$ & $0.05137$\\
$(8,19)$ & $0.051$ & $0.49378$ & $1.26493$ & $0.05144$\\
$(8,21)$ & $0.051$ & $0.48147$ & $1.25833$ & $0.04990$\\
$(9,26)$ & $0.051$ & $0.46952$ & $1.25676$ & $0.04822$\\
$(7,17)$ & $0.151$ & $0.24995$ & $1.24307$ & $0.09955$\\
$(8,19)$ & $0.151$ & $0.24614$ & $1.24240$ & $0.09953$\\
$(8,21)$ & $0.151$ & $0.23412$ & $1.23539$ & $0.09560$\\
$(9,26)$ & $0.151$ & $0.22039$ & $1.23345$ & $0.09111$\\
\end{tabular}
\end{ruledtabular}
\end{table}

\section{Discussion and conclusions}\label{sec:conclusion}

The exact scalar-pair singlet at $q=1$ provides a useful reference for understanding spatial correlations in a finite bosonic system and their evolution beyond the LLL approximation. Within the LLL, the two-particle reduced density matrix reveals the coexistence of the scalar $J=0$ and interaction-penalized $J=2$ pair channels for even $N>2$. Their analytically determined weights account for the full angular dependence of the two-body correlation. In particular, $g_N^{(2)}(0)$ increases with $N$, reaching unity at $N=12$ and approaching $6/5$ as $N\to\infty$. Thus the scalar-pair structure of the many-body singlet does not require every pair to avoid coincidence. The pair-channel description explains how nonzero short-range correlations arise from the coherent superposition of different pair coverings.

The real-space bipartition provides a complementary characterization of the singlet. The regional-mode decomposition reduces the calculation of the reduced density matrix to a finite-dimensional problem without discretizing the spherical surface. For $N=12$--$60$, the entropy approximately follows the empirical form $S_A\simeq1.5103\ln(N-2.3385)(\sin\theta_c)^{1.2019}$. The logarithmic dependence is consistent with the restricted number of occupied modes: at fixed $q=1$, region $A$ has at most three populated regional modes, and its accessible Fock-space dimension grows only polynomially with $N$. The angular dependence reflects the different weights of these orbitals on either side of the cut. Since the monopole strength is held fixed as $N$ increases, this finite-$N$ scaling describes a different limit from the conventional large-system boundary law with fixed filling number. 

Beyond the LLL, the ED results for different $N=6 -20$ show that the fidelity becomes increasingly sensitive to the interaction as the particle number grows. The approximate high-fidelity collapse as a function of $\bar\lambda N^{1.352}$ in Fig.~\ref{fig:F} suggests a ground-state validity criterion $\lambda n N^{0.352}\ll\Delta_q$, intermediate between the mean-field condition and the more restrictive condition based on the full LLL bandwidth. This empirical criterion characterizes the onset of fidelity loss over the investigated particle numbers. Yet the total-angular-momentum diagnostics show that rotational symmetry is preserved. The unique singlet in the $q=1$ LLL explains the identity $F_N=W_{\LLL}$: the normalized LLL projection retains its exact scalar-pair form whenever its weight is nonzero, whereas the loss of fidelity measures the transfer of many-body probability to configurations outside the LLL.

This transferred weight has a pronounced effect on short-distance correlations. For $N=6$ at $(l_{\max},E_{\rm cut}/\Delta_q)=(7,17)$ and $\bar\lambda=0.051$, the mean fraction of particles in higher Landau levels is only $0.00911$ and the fidelity remains $0.97009$, yet the coincidence correlation decreases by approximately $38\%$ from its LLL value. The suppression reduces the contact-interaction energy at fixed coupling, while the enhancement at intermediate separations reflects a redistribution of pair probability. These results highlight the distinction between global fidelity, rotational symmetry, and local correlations: a ground state can retain a large LLL projection and its singlet character while exhibiting a substantial change in its real-space pair structure. This distinction is important when assessing the validity of the LLL approximation for observables beyond the energy and one-body density.

This work is supported by the National Natural Science Foundation of China under Grants No.\,12575028 and No.\,12647102.


\begin{thebibliography}{99}
\bibitem{Cooper2008} N. R. Cooper, Rapidly rotating atomic gases, \href{https://doi.org/10.1080/00018730802564122}{Adv. Phys. \textbf{57}, 539 (2008)}.
\bibitem{Viefers2008} S. Viefers, Quantum Hall physics in rotating Bose--Einstein condensates, \href{https://doi.org/10.1088/0953-8984/20/12/123202}{J. Phys.: Condens. Matter \textbf{20}, 123202 (2008)}.
\bibitem{CooperWilkinGunn2001} N. R. Cooper, N. K. Wilkin, and J. M. F. Gunn, Quantum phases of vortices in rotating Bose--Einstein condensates, \href{https://doi.org/10.1103/PhysRevLett.87.120405}{Phys. Rev. Lett. \textbf{87}, 120405 (2001)}.
\bibitem{Haldane1983} F. D. M. Haldane, Fractional quantization of the Hall effect: A hierarchy of incompressible quantum fluid states, \href{https://doi.org/10.1103/PhysRevLett.51.605}{Phys. Rev. Lett. \textbf{51}, 605 (1983)}.
\bibitem{Dirac1931} P. A. M. Dirac, Quantised singularities in the electromagnetic field, \href{https://doi.org/10.1098/rspa.1931.0130}{Proc. R. Soc. Lond. A \textbf{133}, 60 (1931)}.
\bibitem{WuYang1976} T. T. Wu and C. N. Yang, Dirac monopole without strings: Monopole harmonics, \href{https://doi.org/10.1016/0550-3213(76)90143-7}{Nucl. Phys. B \textbf{107}, 365 (1976)}.
\bibitem{Greiter2011} M. Greiter, Landau level quantization on the sphere, \href{https://doi.org/10.1103/PhysRevB.83.115129}{Phys. Rev. B \textbf{83}, 115129 (2011)}.
\bibitem{Zhou2018} X.-F. Zhou, C. Wu, G.-C. Guo, R. Wang, H. Pu, and Z.-W. Zhou, Synthetic Landau levels and spinor vortex matter on a Haldane spherical surface with a magnetic monopole, \href{https://doi.org/10.1103/PhysRevLett.120.130402}{Phys. Rev. Lett. \textbf{120}, 130402 (2018)}.

\bibitem{WangZhengCompanion} M.-J. Wang and J.-H. Zheng, Cluster condensation and symmetry-protected thermal rigidity of Bose gases on the Haldane sphere, \href{https://arxiv.org/abs/2611.02799}{arXiv:2611.02799 (2026)}.
\bibitem{LiHaldane2008} H. Li and F. D. M. Haldane, Entanglement spectrum as a generalization of entanglement entropy: Identification of topological order in non-Abelian fractional quantum Hall effect states, \href{https://doi.org/10.1103/PhysRevLett.101.010504}{Phys. Rev. Lett. \textbf{101}, 010504 (2008)}.
\bibitem{Chandran2011} A. Chandran, M. Hermanns, N. Regnault, and B. A. Bernevig, Bulk-edge correspondence in entanglement spectra, \href{https://doi.org/10.1103/PhysRevB.84.205136}{Phys. Rev. B \textbf{84}, 205136 (2011)}.
\bibitem{Thomale2010} R. Thomale, A. Sterdyniak, N. Regnault, and B. A. Bernevig, Entanglement gap and a new principle of adiabatic continuity, \href{https://doi.org/10.1103/PhysRevLett.104.180502}{Phys. Rev. Lett. \textbf{104}, 180502 (2010)}.
\bibitem{Zozulya2007} O. S. Zozulya, M. Haque, K. Schoutens, and E. H. Rezayi, Bipartite entanglement entropy in fractional quantum Hall states, \href{https://doi.org/10.1103/PhysRevB.76.125310}{Phys. Rev. B \textbf{76}, 125310 (2007)}.
\bibitem{DubailReadRezayi2012} J. Dubail, N. Read, and E. H. Rezayi, Real-space entanglement spectrum of quantum Hall systems, \href{https://doi.org/10.1103/PhysRevB.85.115321}{Phys. Rev. B \textbf{85}, 115321 (2012)}.
\bibitem{Sterdyniak2012} A. Sterdyniak, A. Chandran, N. Regnault, B. A. Bernevig, and P. Bonderson, Real-space entanglement spectrum of quantum Hall states, \href{https://doi.org/10.1103/PhysRevB.85.125308}{Phys. Rev. B \textbf{85}, 125308 (2012)}.
\bibitem{AnandSreejith2023} A. Anand and G. J. Sreejith, Real-space entanglement spectra of lowest Landau level projected fractional quantum Hall states using Monte Carlo methods, \href{https://doi.org/10.1103/PhysRevB.107.085101}{Phys. Rev. B \textbf{107}, 085101 (2023)}.
\bibitem{MorrisFeder2006} A. G. Morris and D. L. Feder, Validity of the lowest-Landau-level approximation for rotating Bose gases, \href{https://doi.org/10.1103/PhysRevA.74.033605}{Phys. Rev. A \textbf{74}, 033605 (2006)}.
\bibitem{BisharaNayak2009} W. Bishara and C. Nayak, Effect of Landau level mixing on the effective interaction between electrons in the fractional quantum Hall regime, \href{https://doi.org/10.1103/PhysRevB.80.121302}{Phys. Rev. B \textbf{80}, 121302(R) (2009)}.
\bibitem{SodemannMacDonald2013} I. Sodemann and A. H. MacDonald, Landau level mixing and the fractional quantum Hall effect, \href{https://doi.org/10.1103/PhysRevB.87.245425}{Phys. Rev. B \textbf{87}, 245425 (2013)}.
\bibitem{SimonRezayi2013} S. H. Simon and E. H. Rezayi, Landau level mixing in the perturbative limit, \href{https://doi.org/10.1103/PhysRevB.87.155426}{Phys. Rev. B \textbf{87}, 155426 (2013)}.
\bibitem{Jain2007} J. K. Jain, \emph{Composite Fermions} (Cambridge University Press, Cambridge, 2007), \href{https://doi.org/10.1017/CBO9780511607561}{doi:10.1017/CBO9780511607561}.
\bibitem{SimonRezayiCooper2007} S. H. Simon, E. H. Rezayi, and N. R. Cooper, Pseudopotentials for multiparticle interactions in the quantum Hall regime, \href{https://doi.org/10.1103/PhysRevB.75.195306}{Phys. Rev. B \textbf{75}, 195306 (2007)}.
\bibitem{LawPuBigelow1998} C. K. Law, H. Pu, and N. P. Bigelow, Quantum spins mixing in spinor Bose--Einstein condensates, \href{https://doi.org/10.1103/PhysRevLett.81.5257}{Phys. Rev. Lett. \textbf{81}, 5257 (1998)}.
\bibitem{HoYip2000} T.-L. Ho and S. K. Yip, Fragmented and single condensate ground states of spin-1 Bose gas, \href{https://doi.org/10.1103/PhysRevLett.84.4031}{Phys. Rev. Lett. \textbf{84}, 4031 (2000)}.
\bibitem{KoashiUeda2000} M. Koashi and M. Ueda, Exact eigenstates and magnetic response of spin-1 and spin-2 Bose-Einstein condensates, \href{https://doi.org/10.1103/PhysRevLett.84.1066}{Phys. Rev. Lett. \textbf{84}, 1066 (2000)}.
\bibitem{StamperKurnUeda2013} D. M. Stamper-Kurn and M. Ueda, Spinor Bose gases: Symmetries, magnetism, and quantum dynamics, \href{https://doi.org/10.1103/RevModPhys.85.1191}{Rev. Mod. Phys. \textbf{85}, 1191 (2013)}.
\bibitem{Mueller2006} E. J. Mueller, T.-L. Ho, M. Ueda, and G. Baym, Fragmentation of Bose-Einstein condensates, \href{https://doi.org/10.1103/PhysRevA.74.033612}{Phys. Rev. A \textbf{74}, 033612 (2006)}.
\bibitem{DeSarlo2013} L. De Sarlo, L. Shao, V. Corre, T. Zibold, D. Jacob, J. Dalibard, and F. Gerbier, Spin fragmentation of Bose--Einstein condensates with antiferromagnetic interactions, \href{https://doi.org/10.1088/1367-2630/15/11/113039}{New J. Phys. \textbf{15}, 113039 (2013)}.
\bibitem{RegnaultJolicoeur2003} N. Regnault and Th. Jolicoeur, Quantum Hall fractions in rotating Bose--Einstein condensates, \href{https://doi.org/10.1103/PhysRevLett.91.030402}{Phys. Rev. Lett. \textbf{91}, 030402 (2003)}.
\bibitem{RegnaultJolicoeur2004} N. Regnault and Th. Jolicoeur, Quantum Hall fractions for spinless bosons, \href{https://doi.org/10.1103/PhysRevB.69.235309}{Phys. Rev. B \textbf{69}, 235309 (2004)}.
\bibitem{Schliemann2003} J. Schliemann, Entanglement in SU(2)-invariant quantum spin systems, \href{https://doi.org/10.1103/PhysRevA.68.012309}{Phys. Rev. A \textbf{68}, 012309 (2003)}.
\bibitem{NaraschewskiGlauber1999} M. Naraschewski and R. J. Glauber, Spatial coherence and density correlations of trapped Bose gases, \href{https://doi.org/10.1103/PhysRevA.59.4595}{Phys. Rev. A \textbf{59}, 4595 (1999)}.
    
    \bibitem{KitaevPreskill2006}
A. Kitaev and J. Preskill, Topological entanglement entropy, \href{https://doi.org/10.1103/PhysRevLett.96.110404}{Phys. Rev. Lett. \textbf{96}, 110404 (2006)}.
\bibitem{RodriguezSierra2009}
I. D. Rodr\'iguez and G. Sierra, Entanglement entropy of integer quantum Hall states, \href{https://doi.org/10.1103/PhysRevB.80.153303}{Phys. Rev. B \textbf{80}, 153303 (2009)}.

\bibitem{DingYang2009} W. Ding and K. Yang, Entanglement entropy and mutual information in Bose--Einstein condensates, \href{https://doi.org/10.1103/PhysRevA.80.012329}{Phys. Rev. A \textbf{80}, 012329 (2009)}.
\bibitem{DellAnna2022} L. Dell'Anna, Entanglement properties and ground-state statistics of free bosons, \href{https://doi.org/10.1103/PhysRevA.105.032412}{Phys. Rev. A \textbf{105}, 032412 (2022)}.
\bibitem{WisemanVaccaro2003} H. M. Wiseman and J. A. Vaccaro, Entanglement of indistinguishable particles shared between two parties, \href{https://doi.org/10.1103/PhysRevLett.91.097902}{Phys. Rev. Lett. \textbf{91}, 097902 (2003)}.
\bibitem{GoldsteinSela2018} M. Goldstein and E. Sela, Symmetry-resolved entanglement in many-body systems, \href{https://doi.org/10.1103/PhysRevLett.120.200602}{Phys. Rev. Lett. \textbf{120}, 200602 (2018)}.
\bibitem{Song2012} H. F. Song, S. Rachel, C. Flindt, I. Klich, N. Laflorencie, and K. Le Hur, Bipartite fluctuations as a probe of many-body entanglement, \href{https://doi.org/10.1103/PhysRevB.85.035409}{Phys. Rev. B \textbf{85}, 035409 (2012)}.
\bibitem{Oblak2022} B. Oblak, N. Regnault, and B. Estienne, Equipartition of entanglement in quantum Hall states, \href{https://doi.org/10.1103/PhysRevB.105.115131}{Phys. Rev. B \textbf{105}, 115131 (2022)}.
\end{thebibliography}
\end{document}